\documentclass[letterpaper]{article}

\usepackage[T1]{fontenc}

\usepackage{geometry}
\usepackage{setspace}

\usepackage[articletitle = true,  maxauthors = 0]{achemso}

\usepackage{graphicx}
\usepackage{float}
\newfloat{scheme}{htbp}{los}
\floatname{scheme}{Scheme}
\floatname{chart}{Chart}
\newfloat{graph}{htbp}{loh}
\usepackage{soul}

\usepackage{chemformula} % Formulas using \ch{}
\usepackage[version = 4]{mhchem} % Formulas using \ce{}

\usepackage{authblk}
\author[1]{Alberto Mistroni$^*$}
\author[1]{Yi-Xian Wu}
\author[1]{Yuji Yamamoto}
\author[1]{Henriette Tetzner}
\author[1]{Oksana Fursenko}
\author[1]{Costanza Lucia Manganelli}
\author[1]{Marvin H. Zoellner}
\author[1,2]{Giovanni Capellini}
\author[3]{Michele Virgilio}
\author[3]{Damiano Marian}
\author[4]{Dominique Bougeard}
\author[1]{Marco Lisker $^\diamond$}
\author[1]{Felix Reichmann$^\dagger$}
\affil[1]{IHP - Leibniz Institute for High Performance Microelectronics, Frankfurt (Oder), Germany}
\affil[2]{Dipartimento di Scienze, Università Roma Tre, Roma, Italy}
\affil[3]{Dipartimento di Fisica “E Fermi”, Università di Pisa, Pisa, Italy}
\affil[4]{Fakultät für Physik, Universität Regensburg, Regensburg, Germany}

\title{Impact of gate stacks on 2D electron transport and electrostatic stability in Si/SiGe heterostructures}
\date{$^*$Email: mistroni@ihp-microelectronics.com\\
$^\diamond$Email: lisker@ihp-microelectronics.com\\
    $^\dagger$Email: reichmann@ihp-microelectronics.com}

\begin{document}

\maketitle

\begin{abstract}

 The gate stack is a critical component of semiconductor quantum devices, as its materials and interface properties directly affect electrostatic control, charge noise, and device stability that can ultimately influence qubit performance. Here, we investigate through magnetotransport measurements the impact of gate dielectric material, deposition process and Si cap terminations on Si/SiGe heterostructures fabricated using approaches compatible with scalable, industrial processing of quantum devices. We first show that the oxide deposition technique affects the consumption of the crystalline Si cap: high-density plasma (HDP) deposition promotes more complete cap removal, whereas atomic layer deposition (ALD) provides improved thickness control for the thin oxide layers required in quantum devices but results in substantially less cap consumption. Although the presence of a residual crystalline Si cap (2-5 nm) has no measurable effect on the mobility or percolation density of the buried 2DEG at 1.5 K, it promotes surface-channel formation and introduces pronounced gate voltage hysteresis. In contrast, the device with fully consumed Si cap exhibits no detectable parallel surface conduction even at substantially higher gate voltages and significantly reduced hysteresis, potentially offering improved device stability during gate voltage excursions. We compare HDP \ce{SiO2}, ALD \ce{SiO2}, and ALD \ce{Al2O3} using low-temperature transport measurements. At both 1.5 K and 300 mK, ALD \ce{Al2O3} exhibits lower carrier mobility and a stronger remote Coulomb scattering contribution than ALD \ce{SiO2}. The percolation density remains temperature independent for ALD \ce{SiO2}, whereas it decreases markedly for ALD \ce{Al2O3}, from a higher value at 1.5 K to one comparable to ALD \ce{SiO2} at 300 mK. These results highlight the technological and device-performance trade-offs between oxide thickness control, Si cap thinning, electrostatic stability, and low-temperature transport properties in gate stack fabrication for Si/SiGe quantum devices.

\end{abstract}

\section*{Keywords}
 Silicon Germanium, Quantum wells, Oxides, Hall bar, Cryogenic Transport Measurement

%\section*{Abbreviations}

%Some journals require a list of abbreviations: these normally should be given
%immediately after the keyswords (if required).

\section{Introduction}

Silicon-based heterostructures have emerged as a leading materials platform for gate-defined quantum dots, offering a promising route toward scalable quantum information processors compatible with advanced CMOS technology.\cite{HRL2026}\cite{Neyens2024}\cite{Hubert2025}\cite{HuckemannQDs2025} \cite{MusterShuttling2025} In Si/SiGe filed-effect devices, a surface gate stack is used to induce and control the two-dimensional electron gas (2DEG) into a tensile-strained Si quantum well (QW), and also to provide lateral confinement to define the quantum dot. The 2DEG therefore constitutes a key building block for the realization of gate-defined quantum dot spin qubit. Compared to Si-MOS structures, where electrons are confined directly at the semiconductor–oxide interface, the buried QW in Si/SiGe separates the 2DEG from interfacial defects by a SiGe barrier, granting high-quality 2DEGs with low disorder, while maintaining industrial fabrication compatibility. 

Nevertheless, several material and device level challenges still hinder the realization of large arrays of high-fidelity spin qubits required for fault-tolerant quantum computing. For instance, the uniformity of the electrostatic landscape in the QW causes variations in confinement conditions across a device array, increasing the tuning overhead and complicating shared-gate control strategies.\cite{Meyer2023}\cite{Meyer2023b}
A critical contributor to this issue in Si/SiGe devices is the gate stack, as disorder originating from the oxide and its interface with the semiconductor distorts the charge confinement potential, degrades 2DEG transport properties and exacerbates the charge-noise experienced by quantum dots, thus limiting qubit dephasing times and impairing readout fidelity.\cite{massai2024}\cite{Connors2020}\cite{Mehmandoost2024}\cite{Elsayed2024}\cite{Struck2020} Another commonly observed phenomenon related to gate stack defects, is the drift and hysteresis of the gate voltage necessary to accumulate a stable 2DEG in the QW. These effects originates from bias-induced charging and discharging of trap ensembles located in or near the gate-stack interface, which shift the local electrostatic potential and therefore alter the 2DEG accumulation threshold.\cite{massai2024}\cite{Wolfe2024}\cite{Kaczer2018}\cite{Diebel2025} As a result, the gate voltage needed to confine a single electron typically varies across a device array, reflecting local variations in the electrostatic environment set by the gate stack and its interface, complicating reproducible quantum dot tuning and stable device operation.\cite{Meyer2023}

The gate dielectric and its interface with the heterostructure is a central lever for optimizing Si/SiGe field-effect stacks for spin-qubit devices. Gate stacks used in quantum device research have most commonly employed aluminium oxide (\ce{Al2O3}) and silicon oxide (\ce{SiO2}).\ce{Al2O3} ($\kappa\sim7$) offers a higher dielectric constant than \ce{SiO2} ($\kappa\sim3.9$), enabling stronger electrostatic coupling and lower-voltage operation. While thermally grown \ce{SiO2} is well established in CMOS for providing an exceptionally high-quality interface with Si, in SiGe heterostructures, the relatively high thermal budget associated with thermal oxidation can pose challenges for preserving the desired heterostructure properties and may therefore limit the direct use of thermally grown \ce{SiO2}. Although a recent study suggests that Si/SiGe heterostructures can withstand comparable thermal budgets \cite{LuMistroni2026ThermalBudget}, their integration with thermally grown oxides for quantum-device applications has yet to be demonstrated. Gate dielectrics are therefore commonly formed using lower-temperature deposition techniques, such as atomic layer deposition (ALD) or high-density plasma chemical vapor deposition (HDP-CVD). In this case, the resulting semiconductor/dielectric interface can differ substantially from that of thermally grown \ce{SiO2}, with its properties depending strongly on the deposition chemistry and process conditions. In particular, ALD of \ce{Al2O3} can promote the formation of an interfacial \ce{SiOx} layer, \cite{Simoen2011} while the interface chemistry becomes further complicated in SiGe by the formation of \ce{SiOx} and \ce{GeOx} species. \cite{Zhang2016,Han2016} Therefore,  a direct comparison between ALD-grown \ce{Al2O3} and deposited \ce{SiOx} on SiGe is not straightforward, and the relative interface quality cannot be inferred solely from the dielectric material itself.

Another important element in dielectric interface engineering for Si/SiGe quantum devices is the thin epitaxial Si cap grown on top of the SiGe barrier. This cap was originally introduced to suppress the formation of unstable Ge-based oxides upon air exposure. However, recent work shows that omitting the epitaxial Si cap and instead allowing a controlled Si-rich amorphous termination to oxidize, can still yield a sharp semiconductor–dielectric interface, with low disorder and good threshold-voltage stability.\cite{DegliEsposti2022} 
Furthermore, it has been demonstrated that complete consumption of the Si cap during HDP \ce{SiO2} deposition can still yield devices with good and spatially uniform transport properties. \cite{Mistroni2025} These observations indicate that the role of the Si cap in determining transport performance in such heterostructures remains not fully understood.
Taken together, these considerations highlight that the oxide material, deposition method, and surface termination must be engineered collectively as an interdependent system. Understanding how different oxides, deposition method, and interface termination collectively influence the 2DEG transport properties is therefore essential for engineering a low-disorder electrostatic environment in Si/SiGe devices.

In this work, we systematically compare Si/SiGe heterostructures incorporating different oxide materials, deposition methods, and interface terminations, evaluating their impact on 2DEG transport metrics such as mobility and percolation density as relevant indicators of the disorder landscape and its implications for charge noise in quantum-dot devices. \cite{Rahman2026} Our results reveal how oxide choice and interfacial design govern disorder in buried Si quantum wells, providing guidance for material stacks optimized for scalable, CMOS-compatible spin-qubit architectures.

\section{Experimental Section}
\subsection{Device growth and fabrication}
All Si/SiGe heterostructures  were grown in an industry-standard BiCMOS pilot line on 200 mm Si (100) wafers using a ASM Epsilon 2000 reduced pressure chemical vapor deposition (RPCVD) reactor.\cite{Mistroni2024,Mistroni2025}. Starting from the Si substrate, the heterostructure is composed of a 4 $\mu$m thick forward-graded Si$_{\text{1-x}}$Ge$_{\text{x}}$ buffer layer with Ge concentration increasing to x = 0.33, followed by a a 2.7 $\mu$m thick Si$_{\text{0.67}}$Ge$_{\text{0.33}}$ strain-relaxed buffer layer with constant composition. After chemical mechanical polishing (CMP) of the buffer surface, a 100 nm-thick Si$_{\text{0.67}}$Ge$_{\text{0.33}}$ bottom barrier layer was grown. Subsequently, an 8 nm Si-QW and a 38 nm Si$_{\text{0.67}}$Ge$_{\text{0.33}}$ top barrier were grown at at 600 \textdegree C, , followed by a 6 nm epitaxial Si cap grown at 700 \textdegree C, which was subsequently fully or partially consumed during device processing.

\begin{figure}
    \centering
    \includegraphics[]{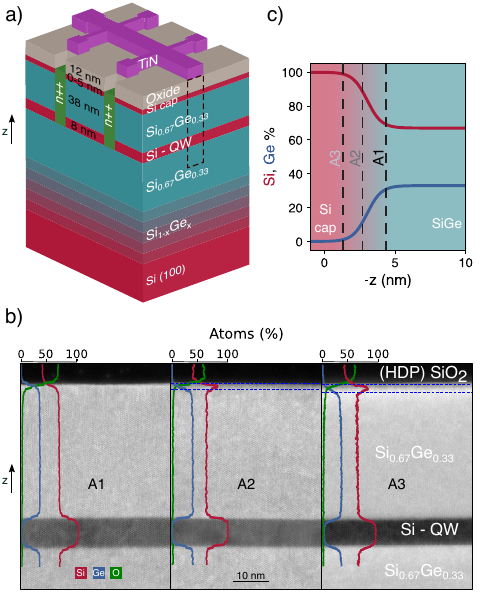}
    \caption{(a) Schematic of the fabricated HB-FET device, with the layer structure and thicknesses indicated. The dotted region marks the area investigated by STEM. (b) Dark-field STEM images of devices fabricated from wafers A1, A2, and A3. The overlaid colored lines show the elemental composition extracted from EDX line scans, highlighting the different Si-cap terminations at the semiconductor/dielectric interface. (c). Schematic representation of the SiGe/Si cap interface composition profile, based on STEM image analysis. The vertical dashed lines indicate the estimated final Si-cap/SiGe interface positions after device fabrication for wafers A3, A2, and A1, highlighting the different residual Si-cap thickness.}
    \label{fig:STEM_EDX}
\end{figure}

Hall-bar field-effect transistors (HB-FETs) shown in Fig. ~\ref{fig:STEM_EDX}(a), were fabricated using CMOS-compatible processing. Ohmic contacts were formed by selective phosphorus ion implantation followed by dopant activation using rapid thermal annealing at 700 \textdegree C. \cite{Fidorra2026}
All samples investigated in this work feature a nominal gate dielectric thickness of 10 nm. Wafers A1, A2, and A3 employ a \ce{SiO2} gate dielectric deposited by a high-density plasma (HDP) process using \ce{SiH4} and \ce{O2} precursors. The deposition was performed at substrate temperatures below 300 \textdegree C with the RF coil generator operated at low power. The short deposition times required for such thin oxide layers makes precise thickness control challenging.
Wafer B incorporates a 10 nm SiO$_2$ layer deposited at 300 \textdegree C by plasma-enhanced ALD using bis(diethylamino)silane (BDEAS) as the precursor and H$_2$O as the oxidant.\cite{Reichmann_2024}. Compared to the HDP process, the longer deposition times associated with ALD provides improved control over the oxide thickness.
Wafer C employs an \ce{Al2O3} gate dielectric deposited at 300 \textdegree C by ALD using trimethylaluminum (TMA) and \ce{H2O} as the precursor and oxidant, respectively.
Both HDP and plasma-enhanced ALD promote the conversion of crystalline Si into \ce{SiO_x}, with more pronounced Si cap consumption observed for HDP. During plasma-assisted oxide deposition, reactive oxygen species oxidize the underlying crystalline Si, converting part of the Si cap into interfacial \ce{SiO_x}. \cite{BoHyun2003,Boogaard2009} The greater Si cap consumption observed for HDP may therefore be attributed to differences in plasma characteristics, such as ion energy and reactive oxygen species flux.
In wafer A1, the Si cap was almost completely consumed before oxide deposition, resulting in a SiGe/\ce{SiO_2} interface after the complete fabrication procedure. The resulting structure is shown in figure ~\ref{fig:STEM_EDX}(b). Both the dark-field scanning transmission electron microscopy (STEM) image and the overlaid energy dispersive X-ray spectroscopy (EDX) line profile confirm the absence of a residual Si cap between the oxide and the SiGe barrier. 

In wafer A2, the Si cap was only partially consumed before oxide deposition. As a result, only the lower portion of the original Si cap remains, producing a Si-rich graded interface between the SiGe barrier and the dielectric. This compositional transition is clearly visible as a  peak in the Si concentration in the EDX line profile at the interface. Finally, in wafer A3, a larger fraction of the Si cap was preserved prior to oxide deposition. Consequently, the complete lower SiGe/Si interface is retained together with thin region of pure Si beneath the dielectric. This sample therefore represents the thickest residual Si cap among the three wafers. Figure \ref{fig:STEM_EDX}c schematically illustrates the amount of crystalline Si from the capping layer left between the SiGe and the oxide after fabrication for wafers A1–A3. Wafer A3 retains the thickest layer crystalline Si cap, while the cap is completely consumed in A1, resulting in a direct SiGe/oxide interface.The gate stack was then completed by depositing a TiN top gate via physical vapor deposition (PVD), which was subsequently patterned into a Hall-bar geometry using optical lithography and reactive ion etching (RIE).The main characteristics of the gate stacks fabricated on the wafers used in this work are summarized in table \ref{tab:stackTable}.

\begin{table}[htbp]
    \centering
    \caption{Summary of the relevant characteristics of the wafers investigated in this work. The remaining crystalline Si cap thicknesses were determined from analysis of the STEM images.}
    \label{tab:stackTable}
    \begin{tabular}{lccc}
        \hline
        Wafer ID & Residual crystalline cap thickness (nm) & Dielectric
                  & Dielectric deposition method \\
        \hline
        A1 & 0 & \ce{SiO2} & HDP \\
        A2 & < 2 & \ce{SiO2} & HDP \\
        A3 & < 5 & \ce{SiO2} & HDP \\
        B & < 2 & \ce{SiO2} & ALD \\
        C & < 2 & \ce{Al2O3} & ALD \\
        \hline
    \end{tabular}
\end{table}

\subsection{Self-consistent Schrödinger–Poisson simulations}
The Schrödinger-Poisson solver uses a user-defined Ge composition profile to construct the corresponding band profile, considering strain and temperature effects, and calculates the resulting band structure and energy states. For the A2 and A3 heterotructures, the spatially varying Ge concentration profiles at the semiconductor/dielectric interface, extracted from the STEM measurements described above, were incorporated into the simulations to define the corresponding interface composition (see supporting information).

\subsection{Cryogenic magnetotransport characterization}
The samples in this work were measured in an Oxford Instrument TeslatronPT and  Kiutra L-type Rapid cryostats, with their base temperatures at 1.5K and 300 mK, respectively.
For Hall measurements, an oscillating drain–source bias at a frequency of 17 Hz was applied to the Hall-bar channel using a lock-in amplifier through a 1 M$\Omega$ series resistor.
The transverse ($\rho_{\text{xy}}$) and longitudinal ($\rho_{\text{xx}}$) resistivities were determined by sweeping the out-of-plane magnetic field while simultaneously measuring the transverse (V$_{\text{xy}}$) and longitudinal (V$_{\text{xx}}$) voltages, together with the channel current. The carrier density (n) was extracted from the Hall resistivity according to $\rho_{\text{xy}}=B_{\perp}$/(en), where B$_{\perp}$ is the perpendicular magnetic field and $e$ is the elementary charge. The longitudinal conductivity $\sigma_{\text{xx}}$ was obtained by inversion of the resistivity tensor, and the carrier mobility was subsequently calculated as  $\sigma_{\text{xx}}$=ne$\mu$. 

To investigate the evolution of the carrier density and threshold voltage as a function of gate voltage history, gate voltage ladder measurements were performed at a constant perpendicular magnetic field B = 300 mT, matching the maximum value used for the Hall sweeps. The gate voltage was increased in discrete  steps of variable voltage size and held constant for 120 s at each step, while the transverse voltage and channel current were continuously recorded to calculate the Hall resistivity $R_{\mathrm{xy}}$ and estimate the carrier density $n_{\mathrm{est}}$. Following each holding period, the gate voltage was rapidly swept down until the device was switched off and subsequently swept back to its previous value, using a sweep rate of 100 mV/s. The threshold voltage $V_{\mathrm{thr}}$ was extracted from both sweep directions using a channel current threshold value of 25 nA. After restoring the gate voltage, $R_{\mathrm{xy}}$ was monitored for an additional 30–60 s to assess the influence of the threshold voltage measurement on the charge configuration. The carrier density ($n_{\mathrm{est}}$) was estimated from $R_{\mathrm{xy}}$ using a calibration obtained by comparing the average Hall resistance measured during the 120 s holding periods with the carrier density extracted from conventional Hall measurements at the corresponding gate voltages. The threshold-voltage shift $\Delta V_{\mathrm{thr}}$ was determined relative to its initial value.

Shubnikov-de Haas (SdH) oscillations were analyzed to extract the quantum lifetime, $\tau_q$. The slowly varying background of the longitudinal resistivity, $\rho_{xx}$, was determined from the mean of the upper and lower envelopes of the oscillations and subtracted to obtain the oscillatory component, $\Delta\rho_{xx}$. The oscillation amplitude was then fitted to
\begin{equation}
    \Delta\rho_{xx}
    = 4\rho_0 \chi_T
    \exp\left(-\frac{\pi}{\omega_c\tau_q}\right),
\end{equation}
where
\begin{equation}
    \chi_T =
    \frac{2\pi^2 k_B T/\hbar\omega_c}
    {\sinh\left(2\pi^2 k_B T/\hbar\omega_c\right)},
    \qquad
    \omega_c = \frac{eB}{m^*},
\end{equation}
and $m^*=0.19m_e$ is the effective electron mass.

\subsection{Ellipsometry measurements}
Spectroscopic ellipsometry was performed using a Spectra Film F1 from KLA at different stages of fabrication process to monitor changes in the thickness of various Si/SiGe heterostructure layers. The measured ellipsometric parameters were fitted using a multilayer optical model accounting for the heterostructure composition and dielectric layers. By comparing the extracted thicknesses before and after selected fabrication steps, changes associated with material deposition, oxidation, and surface processing were estimated.

\section{Results and Discussion}
\subsection{Impact of residual Si cap layer}
The gate-stack fabrication process determines the final interface between the SiGe heterostructure and the gate dielectric by controlling the amount of Si cap remaining after processing. To systematically investigate the influence of this interface on the resulting device transport performance and electrostatic behavior, three wafers with nominally identical SiGe heterostructures were fabricated using different Si cap consumption conditions. This resulted in three distinct interface configurations, ranging from a SiGe/oxide interface (A1) to structures with progressively thicker residual Si caps (A3).

\begin{figure}
    \centering
    \includegraphics[]{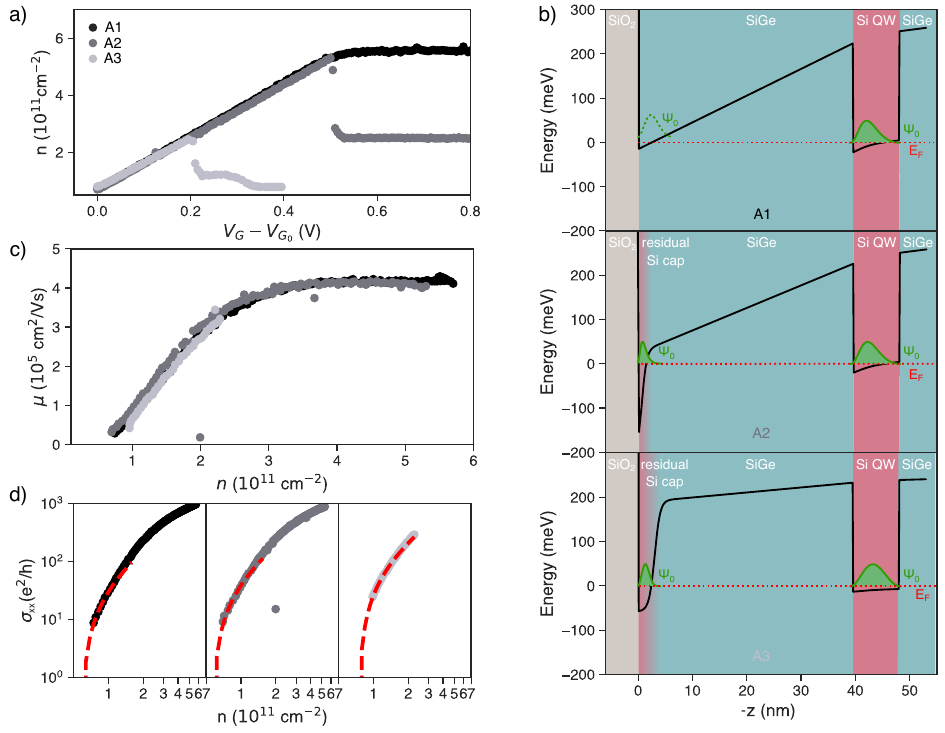}
    \caption{Magnetotransport measurements of devices from wafers A1, A2, and A3 at 1.5 K, together with SP simulations. (a) QW carrier density, $n$, as a function of gate voltage $V_\mathrm{G}$ normalized to the initial voltage value $V_\mathrm{G_0}$ (b) Conduction band profiles  showing the formation of the surface accumulation layer for the three interface configurations. The semiconductor/dielectric interface profiles used in the simulations were extracted from the corresponding STEM images.Shaded wavefunction envelopes ($\Psi$) indicate occupied subbands. (c) Carrier-density-dependent mobility, $\mu(n)$. (d) Longitudinal conductivity, $\sigma_{\mathrm{xx}}$, as a function of carrier density, used to extract the percolation density using the percolation model. The red dashed lines indicate the corresponding fits.}
    \label{fig:Cap_transport_SIM}
\end{figure}

Figure ~\ref{fig:Cap_transport_SIM} summarizes the low-temperature (1.5 K) transport properties of representative HB-FET devices fabricated from wafers A1–A3. The dependence of the QW electron density $n$ on the normalized gate voltage is shown in Fig. ~\ref{fig:Cap_transport_SIM}(a) . The device fabricated from wafer A1, in which the Si cap was completely consumed prior to oxide deposition, exhibits the characteristic behavior previously reported for HB-FETs with consumed Si cap, \cite{Mistroni2025}. Above the threshold voltage, the QW electron density increases linearly with gate bias, reflecting the capacitive coupling between the top gate and the buried channel. At higher gate voltages, the electron density reaches a plateau where further electron accumulation in the QW is balanced by electron loss through tunneling toward the surface.\cite{Lu2011}

The device fabricated from wafer A2 initially follows the same behavior as sample A1 with fully consumed Si cap. However, before the saturation regime is reached, the measured QW electron density exhibits an abrupt decrease, followed by a broad voltage range over which it remains nearly constant. This behavior is consistent with the formation of a conductive surface channel at the semiconductor/dielectric interface. Once this channel forms, it partially screens the electric field from the gate, substantially reducing the electrostatic coupling to the buried QW. Therefore, additional gate bias primarily increases the carrier density in the surface channel rather than in the buried QW. The initial reduction of the measured density is consistent with the redistribution of charge accompanying the onset of the surface channel. \cite{Chiao2014, Su2019} The same behavior is observed for the device from wafer A3, although the onset occurs at significantly lower gate voltage, indicating that a thicker residual Si-rich cap region promotes earlier formation of the surface accumulation layer.

The electron mobility as a function of QW carrier density is shown in Fig. ~\ref{fig:Cap_transport_SIM}(c) for the three devices, in the density range before the surface channel formation. Despite the different $V_{surf}$, the mobility curves nearly overlap over the entire density range investigated, indicating that the transport properties of the buried 2DEG are essentially unaffected by the different Si cap configurations. This conclusion is further supported by the percolation density extracted from conductivity measurements (Fig. ~\ref{fig:Cap_transport_SIM}(d)), which provides an estimate of the minimum carrier density required to establish a continuous conducting path through the disorder potential in the QW. The extracted values are comparable for all three wafers and fall within the device-to-device variation previously reported for this heterostructure. \cite{Mistroni2025} Since the percolation density in these Si/SiGe heterostructures is primarily governed by remote Coulomb disorder arising from charged defects at the semiconductor/dielectric interface,\cite{Tracy2009,DasSarma2013,DasSarma2019} the similar percolation densities suggest that the three fabrication processes result in comparable interface defect densities. Therefore, although the residual Si cap substantially impacts the onset of surface channel formation, it does not measurably alter the disorder landscape experienced by electrons in the buried QW.

To understand the origin of the different onset voltages for surface-channel formation, self-consistent Schrödinger-Poisson (SCSP) simulations  were performed using interface geometries estimated with STEM profiles analysis of Fig. ~\ref{fig:STEM_EDX}. The calculated conduction band profiles for the three interface configurations are shown in Fig. ~\ref{fig:Cap_transport_SIM}(b).
For the SiGe/dielectric interface (wafer A1 in Fig. ~\ref{fig:Cap_transport_SIM}(b)),the simulations predict that, at sufficiently high gate voltage, the conduction-band edge of the upper SiGe layer bends to form a triangular quantum well at the oxide/semiconductor interface, no corresponding density reduction is observed experimentally in A1, even at the highest gate voltages investigated. This discrepancy may be explained by the progressive charging of interface trap states, which screens the gate field and limits further band bending\cite{massai2024}, preventing the ground energy subband of the triangular well from reaching the Fermi level and becoming populated. The hysteresis and threshold-voltage measurements discussed in the following section provide further support for this interpretation.
%the conduction band minima remains relatively high at the semiconductor/dielectric interface, and a large electric field induced by the metal gate is required to bend the bands sufficiently to create a triangular surface quantum well capable of supporting electron accumulation. 
For wafer A2 (Fig. ~\ref{fig:Cap_transport_SIM}(c)), the partial preservation of the Si cap bottom interface leaves a thin Si-rich graded region at the interface. Because the conduction band edge of Si lies below that of the surrounding SiGe alloy, this Si-rich region locally lowers the conduction band minimum, producing a shallower potential well that requires less band bending to confine electrons , resulting in a reduction of the predicted surface channel voltage onset.
Finally, for wafer A3 (Fig. ~\ref{fig:Cap_transport_SIM}(d)), where a thicker portion of the Si cap remains beneath the dielectric, the Si-rich region forms an even deeper potential well at the surface. The ground-state energy of the surface quantum well is therefore reduced further, allowing electron accumulation at substantially lower gate bias and yielding the lowest predicted onset voltage.

Overall, the simulations reproduce the experimentally observed trend in the onset voltage for surface-channel formation, although they systematically underestimate its magnitude. This may be attributed to additional effects not included in the present model, such as fixed charges and trap states at the semiconductor/dielectric interface, as well as local variations in the actual cap thickness that can alter the local electrostatic environment \cite{Chou2018,Su2019,massai2024} and the confinement potential of the surface quantum well, thereby affecting the onset voltage of the surface channel $V_{\mathrm{surf}}$ in real devices.

\begin{figure}
    \centering
    \includegraphics[]{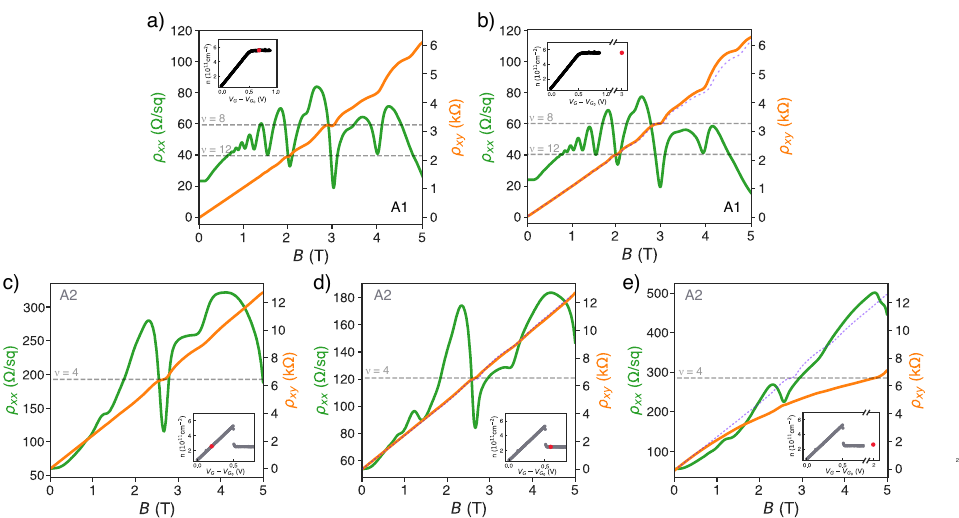}
    \caption{Quantum Hall effect (QHE) measurements performed at 1.5 K. The insets show the n$(V_{\mathrm{G}} - V_{\mathrm{G_0}})$ characteristics, with red markers indicating the operating points at which the measurements were performed. Panels (a, b) correspond to device A1 without a residual Si cap, while panels (c–e) correspond to device A2 with a thin residual Si cap. Horizontal grey dashed lines indicate the Hall resistivity values corresponding to relevant integer filling factors. The $\rho_{\mathrm{xy}}$ curves in panels (a) and (c) are used as references and superimposed as purple dotted lines in panel (b) and panels (d, e), respectively, to highlight deviations from the reference behavior indicative of possible parallel conduction.}
    \label{fig:Cap_QHE}
\end{figure}

To further investigate the formation of a parallel surface conduction channel, QHE measurements were performed at selected gate voltages on devices A1 and A2. For the device A1 with no remaining Si cap, the QHE traces acquired immediately after density saturation (Fig. ~\ref{fig:Cap_QHE}(a)) and at a substantially higher gate voltage (Fig. ~\ref{fig:Cap_QHE}(b)) are nearly identical. This is further evidenced by the close overlap of the corresponding $\rho_{\mathrm{xy}}$ curves, indicating no appreciable traces of a parallel conduction channel even at high gate voltages. For device A2, the QHE traces acquired before (Fig. ~\ref{fig:Cap_QHE}(c)) and immediately after (Fig. ~\ref{fig:Cap_QHE}(d)) the density collapse remain qualitatively similar, with more pronounced quantum Hall features after the collapse, consistent with the observed mobility enhancement. However, at a substantially higher gate voltage (Fig. ~\ref{fig:Cap_QHE}(e)), pronounced deviations in both $\rho_{\mathrm{xx}}$ and $\rho_{\mathrm{xy}}$ emerge relative to the reference trace, providing strong evidence of parallel conduction. These observations suggest that, although a surface channel may already be populated immediately after the density collapse, its conductivity remains sufficiently low to contribute negligibly to transport, while providing additional screening of the potential disorder in the buried QW and thereby improving its mobility. At higher gate voltages, the increasing conductivity of this channel leads to an appreciable contribution to the overall transport and consequently to the distortion of the QHE response.

\begin{figure}
    \centering
    \includegraphics[]{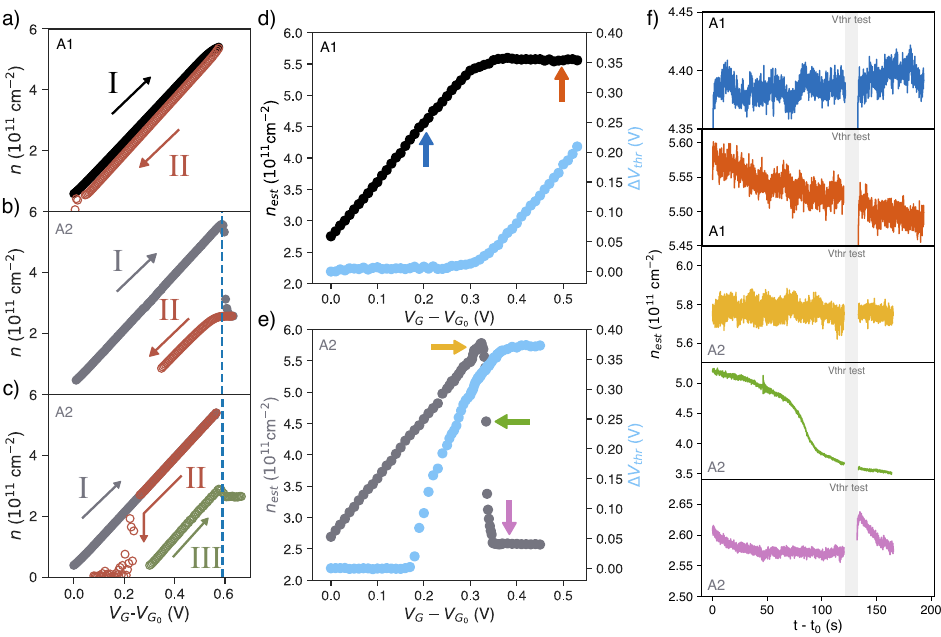}
    \caption{Hysteresis and time-dependent carrier density in devices A1 (no residual Si cap) and A2 (thin residual Si cap) at 1.5 K. (a–c) Carrier density as a function of gate voltage normalized as respect to the initial voltage value $V_{\mathrm{G}} - V_{\mathrm{G_0}}$,  for different sweep sequences. Roman numerals and arrows indicate the chronological order and direction of subsequent sweeps. Sequences I and II were recorded consecutively, whereas sequence III was recorded several hours after the completion of sequence II.(d, e) Estimated carrier density, $n_{\mathrm{est}}$, and threshold-voltage shift, $\Delta V_{\mathrm{thr}}$, extracted from gate-voltage ladder measurements on devices A1 and A2, respectively. The threshold-voltage shift becomes significant near density saturation in A1, whereas in A2 it precedes the density collapse. (f) Time evolution of $n_{\mathrm{est}}$ at selected gate voltages, indicated by the corresponding colored arrows in (d, e). The grey shaded regions indicate the time intervals during which the threshold-voltage measurements were performed.}
    \label{fig:Cap_hysteresis}
\end{figure}

We then investigate how the different capping interfaces might affect the charge accumulation at the SiGe/oxide interface by probing the hysteretic behavior of the carrier density. Figures \ref{fig:Cap_hysteresis}(a–c) show the Hall electron density $n$ during consecutive Hall measurements at different gate voltages for devices A1 and A2. While the  device with no residual Si cap exhibits negligible hysteresis over the investigated linear $n({\mathrm{V_G}-\mathrm{V_{G_0}}})$ range, A2 displays a pronounced shift of the depletion voltage following a gate excursion beyond $V_{\mathrm{surf}}$. Remarkably, a comparable shift is observed in a subsequent forward sweep even when the initial gate excursion is stopped just below $V_{\mathrm{surf}}$, indicating that persistent charge accumulation can occur without an observable density collapse during the initial forward sweep.
To gain further information on this different hysteretic behavior of the two devices, we performed a gate voltage ladder measurements as described in the methods section. Figures \ref{fig:Cap_hysteresis}(d,e) show the extracted carrier density $n_{\mathrm{est}}$ and threshold-voltage shift $\Delta V_{\mathrm{thr}}$. The agreement between $n_{\mathrm{est}}$ and the density extracted from conventional Hall measurements (see supporting information) indicates that the rapid depletion and reaccumulation of the buried QW during threshold-voltage test do not significantly alter the overall density evolution. For device A1, $\Delta V_{\mathrm{thr}}$ starts increasing appreciably near the onset of density saturation, consistent with the progressive filling of interface trap states through field-assisted tunneling from the buried QW, potentially via a Fowler–Nordheim mechanism \cite{Lu2011,Su2019}. The resulting charge accumulation screens the gate field, limiting further band bending and potentially preventing the population of the SiGe surface quantum well. This interpretation is supported by the time traces in Fig. \ref{fig:Cap_hysteresis}(f), that shows a nearly constant $n_{\mathrm{est}}(t)$ during the hold time in the linear regime and a gradual decrease in the saturation regime, when $n({\mathrm{V_G}-\mathrm{V_{G_0}}})$ is flat, consistent with ongoing charge transfer. Device A2 with residual thin Si cap, on the other hand, exhibits a different behavior: $\Delta V_{\mathrm{thr}}$ increases substantially while the carrier density still follows its initial linear dependence on gate voltage and saturates shortly after the density collapse (Fig. \ref{fig:Cap_hysteresis}(e)). The corresponding time traces reveal a relatively stable carrier density before and after the collapse, but a pronounced decrease during the holding period within the transition region. The decoupling between $n_{\mathrm{est}}$ and $\Delta V_{\mathrm{thr}}$ is not in agreement with a one-dimensional electrostatic model in which persistent trapped charges and surface-well electrons are represented by spatially uniform charge sheets. A possible explanation is the spatially nonuniform charging of interface traps and/or the formation of electron puddles in the surface quantum well. While the Hall density predominantly probes the region surrounding the Hall cross, the device threshold voltage can be governed by local transport bottlenecks along the channel. Carriers may be supplied by the ohmic contacts through lateral propagation or by local tunneling from the buried QW, facilitated by spatial variations in the conduction-band profile and, consequently, in the tunneling probability. The precise mechanism underlying such spatially nonuniform charge accumulation cannot be established from the present measurements alone and would require further dedicated investigation.

\subsection{Oxide and deposition comparison}
Having established the impact of the residual Si cap thickness, we next investigate the influence of the gate dielectric and its deposition technique on the transport properties of the 2DEG. We compare the two commonly used dielectrics for Si/SiGe heterostructures, \ce{SiO2} and \ce{Al2O3}, as well as two deposition techniques for \ce{SiO2}, namely high-density plasma (HDP) deposition and atomic layer deposition (ALD). The deposition technique also has technological implications for the resulting gate stack. In particular, we observed that HDP deposition tends to consume a larger fraction of the Si cap during oxide growth than ALD, which can facilitate the thinning of the crystalline si cap that can be can be beneficial for device stability at high gate voltages, as demonstated in the previous section. On the other hand, depositing the thin oxide layers typically employed in quantum devices, with thicknesses of approximately 5–10 nm, pushes the HDP process toward the lower limit of its practical thickness deposition range, resulting in a deposition times of just a few seconds. This limits the process control and results in a larger wafer-scale variation in oxide thickness for HDP compared with ALD, as illustrated by the in-line ellipsometry measurements in Fig. ~\ref{fig:Cap_hysteresis}(a).

\begin{figure}
    \centering
    \includegraphics[]{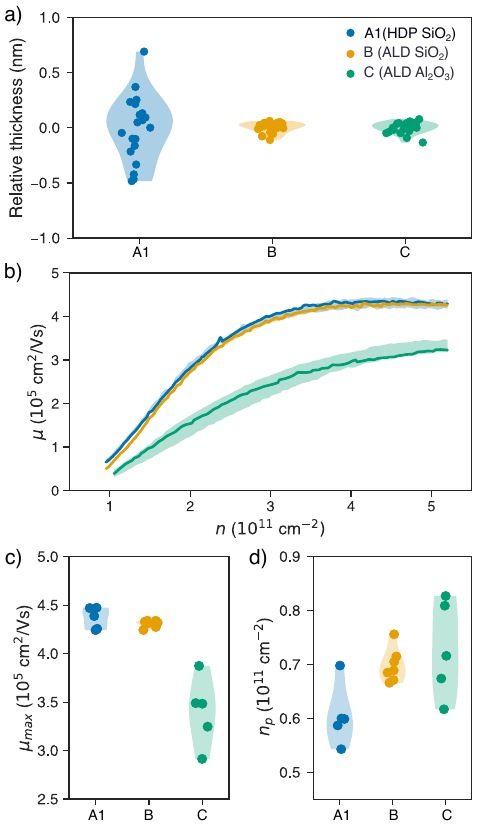}
    \caption{(a) Relative oxide thickness measured by in-line ellipsometry over 21 points across the wafer area after oxide deposition with superimposed violin plots showing the data distribution. Wafers with ALD oxides have interfaces similar to wafer A2 from the previous section. (b) Mobility curves ($\mu(n)$) of the measured devices from the three wafers. The solid line represents the median curve, and the shaded area represents the interquartile range (25th–75th percentile). (c, d) Distributions of maximum mobility (c) and percolation density (d) for the measured samples. Magnetotransport measurements at 1.5 K were performed on 4 devices from the wafer with HDP \ce{SiO2}, 6 devices from the wafer with ALD \ce{SiO2}, and 5 devices from the wafer with \ce{Al2O3} oxide. }
    \label{fig:Oxides_transport}
\end{figure}

Figures  ~\ref{fig:Cap_hysteresis}(b–d) summarize the transport properties measured at 1.5 K for randomly selected HB-FET devices fabricated on three wafers with nominally identical heterostructures, employing HDP \ce{SiO2} (A1), ALD \ce{SiO2} (B), and  ALD \ce{Al2O3} (C) as gate dielectrics. EDX measurements confirmed that the ALD \ce{SiO2} and \ce{Al2O3} samples retain a residual Si cap, similar to wafer A2 discussed in the previous section.

The density-dependent mobility shown in ~\ref{fig:Oxides_transport}(b) demonstrates that all the HDP and ALD \ce{SiO2} devices exhibit very similar average mobility over the entire investigated density range, with only relatively small device-to-device variations. In contrast, the \ce{Al2O3} devices show systematically lower mobility. This behavior is consistent with the generally higher density of electrically active interface defects reported for \ce{Al2O3}/Si interfaces compared with high-quality Si/\ce{SiO2} interfaces. \cite{Wilk2001, Connors2020} Such defects can act as remote Coulomb scattering centers and therefore reduce the mobility of the 2DEG. 
Moreover, the mobility of the \ce{Al2O3} devices exhibits a stronger density dependence than that of the \ce{SiO2} devices in the investigated high-density range ($4.5\times10^{11} < n < 5.5 \times 10^{11}$ cm$^{-2}$). To quantify this behavior, we extract the power-law exponent $\alpha \approx d\log{\mu}/d\log{n}$  from the median $\mu(n)$ curves in the density range. We obtain $\alpha_{\ce{SiOx}} = -0.1$, in agreement with previous results, \cite{Mistroni2025} whereas the \ce{Al2O3} devices exhibit a substantially larger exponent of $\alpha_{\ce{AlOx}} = 0.41$. The increased density dependence observed in the \ce{Al2O3} devices may indicate a stronger contribution from remote Coulomb scattering, for which the mobility is expected to exhibit a stronger density dependence. \cite{Monroe93, Laroche2015} However, the extracted exponent does not quantitatively match the theoretical dependence expected for remote Coulomb scattering \cite{Monroe93} suggesting that this scattering mechanism is enhanced in the \ce{Al2O3}, devices but does not necessarily constitute the dominant scattering mechanism. A more quantitative assessment of the relevant scattering mechanisms is provided in the following section.
The percolation-density distributions for the three sets of devices are shown in Fig. 5(d). Both the ALD-oxides devices exhibit a higher average percolation density than the HDP \ce{SiO2} devices, while the \ce{Al2O3} devices also show the largest device-to-device spread. The slightly higher $n_p$ observed for the ALD devices may indicate a modest increase in the effective disorder potential compared with the HDP device, however, the origin of this small difference cannot be established from the present measurements alone. Although the \ce{Al2O3} devices exhibit a slightly higher $n_p$ and a broader distribution at T=1.5K, the difference from the \ce{SiO2} devices is less pronounced than expected, given the sensitivity of $n_p$ to potential disorder from remote charges at the oxide/semiconductor interface. The broader distribution may nevertheless indicate greater variability in the disorder experienced by the 2DEG, potentially reflecting variations in the oxide/semiconductor interface,

\begin{figure}
    \centering
    \includegraphics[width=1\linewidth]{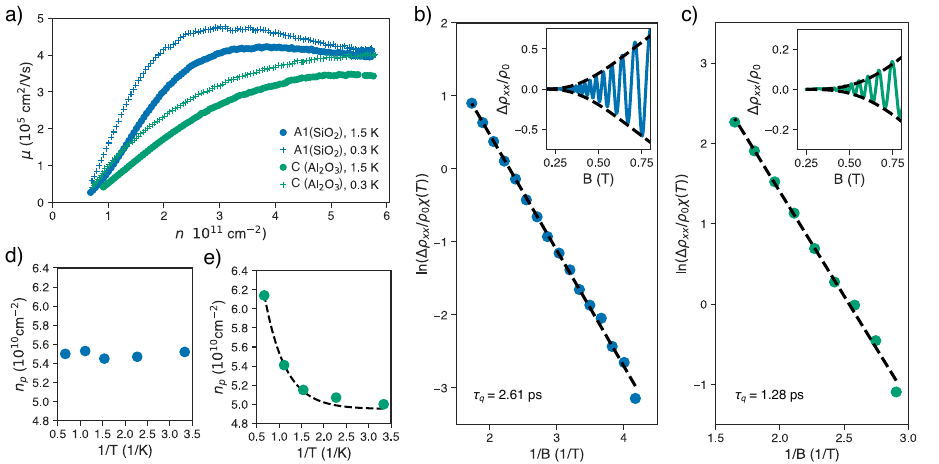}
    \caption{Transport characteristics compared at 1.5 K $\le$ T $\le$ 0.3 K for two devices fabricated with HDP \ce{SiO2} and ALD \ce{Al2O3}. (a) Mobility curves ($\mu(n)$) for the two devices measured at 1.5 K (solid dots) and 0.3 K ("+" symbols). (b, c) Dingle plot and fit of the SdH oscillation envelope, used to extract the quantum lifetime $\tau_q$ of the two devices, measured at T = 0.3 K and $n = 6\times 10^{11}$ cm$^{-2}$. (d, e) Percolation density $n_p$ extracted from percolation fits as a function of inverse temperature $1/T$, for the two devices with different gate oxides, measured between 1.5 K and 0.3 K. The dashed line represents the fit of $n_p$ to the Arrhenius model.}
    \label{fig:Temp-dependence}
\end{figure}

To further investigate the transport differences induced by the two dielectrics, we performed temperature-dependent transport measurements. Figure ~\ref{fig:Temp-dependence}(a) compares the density-dependent mobility of the device with HDP \ce{SiO2} and the device with ALD \ce{Al2O3} at 1.5 K and 0.3 K. Both devices show an overall increase in mobility across the entire measured density range upon cooling from 1.5 K to 0.3 K. This temperature dependence is consistent with a significant contribution from charged impurity scattering, whose strength is expected to decrease upon cooling, due to the enhanced screening of Coulomb potentials  in the degenerate 2DEG regime. \cite{visser2026} In contrast, scattering mechanisms that are weakly dependent on temperature, such as background impurities and interface-roughness scattering, are expected to provide an approximately temperature-independent contribution to the mobility. \cite{Monroe93} For the \ce{SiO2} device, the mobility enhancement is most pronounced at low density and progressively weakens with increasing density, becoming negligible near the maximum measured density of $6\times 10^{11} cm^{-2}$, consistent with previous reports. \cite{visser2026} For the \ce{Al2O3} device, in contrast, the mobility enhancement after cooling remains roughly constant up to the maximum measured density. This indicates that in the \ce{Al2O3} device, Coulomb scattering from remote charged oxide/interface traps continues to limit mobility even at high density, whereas in the \ce{SiO2} device this scattering channel becomes significantly weaker above $3\times 10^{11} cm^{-2}$.

To further test this interpretation, we extracted the Dingle ratio ($\tau_t/\tau_q$) \cite{Coleridge1991, DegliEsposti2022}  of both devices at high electron density ($6\times 10^{11} cm^{-2}$) and 0.3K (Fig. \ref{fig:Temp-dependence}(b,c)). The quantum lifetime, ($\tau_q$), was extracted from the envelope of the Shubnikov–de Haas (SdH) oscillations in the background-subtracted longitudinal resistivity, ($\rho_{xx}$) as described in the Experimental section. Despite exhibiting comparable mobilities at this density and temperature, the \ce{Al2O3} device shows a substantially higher Dingle ratio (35.5) than the \ce{SiO2} device (17). A larger Dingle ratio reflects a greater relative contribution of small angle scattering, as expected from remote long range Coulomb scatterers such as charged defects located in the oxide or at the oxide/semiconductor interface, compared with large angle scattering arising from more localized disorder. This result provides further evidence that transport in the \ce{Al2O3} device remains significantly influenced by remote Coulomb scattering even at high electron density, compared to the device with \ce{SiO2}.

We also investigated the temperature dependence of the percolation density $n_p$ in the range 1.5 K to 0.3 K (Fig. ~\ref{fig:Temp-dependence}(d–e)). The \ce{SiO2} device shows a percolation density that is essentially temperature-independent over this range. The \ce{Al2O3} device, in contrast, shows a percolation density that decreases monotonically with decreasing temperature, saturating at low T toward a value comparable to that of the SiOx device. This behavior is well captured by an activation-energy model of the form $n_p = n_0 + A \exp(-b/T)$ ,\cite{Tracy2009,Elsayed2026} from which we extract an activation energy of $184$ $\mu eV$ for the \ce{Al2O3} device. The absence of any measurable temperature dependence in the \ce{SiO2} device could indicate that the population of thermally active shallow traps is largely absent, consistent with the typical lower defect density of \ce{SiO2} interfaces compared to ALD-grown \ce{Al2O3}, \cite{Kim2017} and in agreement with the mobility and Dingle ratio results discussed above.

\section{Conclusions}

The gate oxide deposition process affects the resulting SiGe/\ce{SiO2}  interface and the extent of Si cap consumption. Both transport measurements and SCSP simulations suggest that a residual Si cap promotes surface channel formation in the residual crystalline Si-rich cap region, with the onset voltage decreasing as the residual cap thickness increases. In contrast, no evidence of surface-channel formation is observed in the device with fully consumed Si cap, even at substantially higher gate voltages. Despite its significant impact on surface accumulation, at 1.5 K the presence of a thin residual cap has no measurable effect on the mobility or percolation density of the buried 2DEG. However, the presence of a residual Si cap significantly affects the electrostatic stability of the device, introducing pronounced and abrupt gate voltage hysteresis that is much less pronounced in device A1. The distinct evolution of the carrier density and threshold voltage in the capped device suggests a spatially nonuniform electrostatic environment across the Hall bar. Further experimental investigations combined with dedicated two-dimensional electrostatic and transport simulations are required to clarify the underlying charge accumulation mechanisms and their dynamics. The removal of the Si cap may therefore improve device stability and reproducibility during large gate voltage excursions of FET-like devices based on Si/SiGe heterostructures. These findings highlight the importance of controlling Si cap consumption during gate stack fabrication.

From a process perspective, the high-density plasma of HDP deposition is more aggressive toward the residual Si cap, promoting more complete cap consumption/removal. However, depositing oxide thicknesses of approximately 5–10 nm pushes the HDP process toward the lower limit of its practical process window, resulting in less precise wafer-scale thickness control. Plasma-enhanced ALD provides significantly better control and uniformity for such thin oxide layers, owing to its much slower, self-limiting deposition process. However, the less aggressive plasma exposure consumes less of the residual Si cap during deposition, making complete cap removal more challenging.. These results highlight a technological tradeoff between the two approaches to fabricate Si/SiGe-\ce{SiO2} gate stacks for quantum devices.

The choice of dielectric material also has a measurable impact on low temperature transport. ALD \ce{Al2O3} devices exhibit overall lower mobility than \ce{SiO2} devices,with larger Dingle ratio and temperature dependence of the high-density mobility indicating a more significant contribution from remote Coulomb scattering, consistent with a less favorable dielectric/semiconductor interface. At the same time, the percolation density of the ALD devices shows a stronger temperature dependence between 1.5 K and 0.3 K. Interestingly, at T $\le$ 1 K  the percolation densities of the \ce{SiO2} and \ce{Al2O3}devices become comparable, despite the remaining difference in low density mobility. Thus, although \ce{SiO2} remains the preferable dielectric for maximizing mobility and minimizing remote Coulomb scattering, the difference between the two dielectrics in terms of percolation behavior is substantially reduced at the temperatures relevant for quantum device operation.

\section*{Acknowledgements}
This work is part of the joint project QUASAR „Halbleiter-Quantumprozessor mit shuttlingbasierter skalierbarer Architektur“ and is supported by the German Federal Ministry of Research, Technology and Space. We acknowledge the financial support of the Deutsche Forschungsgemeinschaft (DFG, German Research Foundation) via Project-ID No. 289786932 (BO 3140/4-2) and the support of the Bavarian state government with funds from the Hightech Agenda Bavaria, via the Munich Quantum Valley (MQV). 

%Please use ``The authors thank \ldots'' rather than ``The authors would like to
%thank \ldots''.
\section*{Authors Contributions}
\textbf{A. M.:} Writing – original draft \& review \& editing, Conceptualization, Investigation, Visualization, Formal analysis
\textbf{Y. W.}:  Writing – review \& editing, Investigation;
\textbf{Y. Y.}: Writing – review \& editing, Resources;
\textbf{H. T.}: Writing – review \& editing; 
\textbf{O. F.}: Writing – review \& editing, Investigation; 
\textbf{C. L. M.}:  Writing – review \& editing, Resources;
\textbf{M. H. Z.}: Writing – review \& editing;
\textbf{G. C.}: Writing – review \& editing;
\textbf{M. V.}:  Writing – review \& editing, Resources, Investigation;
\textbf{D. M.}:  Writing – review \& editing, Resources, Investigation;
\textbf{D. B.}: Writing – review \& editing, Funding acquisition, Project administration;
\textbf{M. L.}: Writing – review \& editing, Conceptualization, Resources, Project administration; 
\textbf{F. R.}: Writing – review \& editing, Conceptualization, Investigation, Funding acquisition, Project administration.

\section*{Data Availability}

The data that support the findings of this study are available from the corresponding author upon request.

\section*{Conflict of Interest}

The authors declare no conflict of interest.

\section*{Supporting information}

The following file is available free of charge.
\begin{itemize}
  \item Supporting.pdf: Interface profile extraction method, Dark Field STEM and EDX line profile of ALD \ce{SiO2} and \ce{Al2O3} samples, Extended results of the gate voltage ladder test.
\end{itemize}

%%%%%%%%%%%%%%%%%%%%%%%%%%%%%%%%%%%%%%%%%%%%%%%%%%%%%%%%%%%%%%%%%%%%%
%% If you are using classical BibTeX rather than biblatex,
%% remove the \printbibliography and uncomment the \bibliograpy one
%%%%%%%%%%%%%%%%%%%%%%%%%%%%%%%%%%%%%%%%%%%%%%%%%%%%%%%%%%%%%%%%%%%%%
%\printbibliography
\bibliography{refs.bib}

@article{massai2024,
  author  = {Massai, L. and Het{\'e}nyi, B. and Mergenthaler, M. and others},
  title   = { Impact of interface traps on charge noise and low-density transport properties in Ge/SiGe heterostructures.},
  journal = {Commun Mater},
  year    = {2024},
  volume  = {},
  number  = {5},
  pages   = {121},
  doi     = {10.1038/s43246-024-00563-8}
}

@article{Connors2020,
  title = {Low-frequency charge noise in Si/SiGe quantum dots},
  author = {Connors, Elliot J. and Nelson, JJ and Qiao, Haifeng and Edge, Lisa F. and Nichol, John M.},
  journal = {Phys. Rev. B},
  volume = {100},
  issue = {16},
  pages = {165305},
  numpages = {6},
  year = {2019},
  publisher = {American Physical Society},
  doi = {10.1103/PhysRevB.100.165305},
  url = {https://link.aps.org/doi/10.1103/PhysRevB.100.165305}
}

@article{Mehmandoost2024,
  title = {Decoherence induced by a sparse bath of two-level fluctuators: Peculiar features of $1/f$ noise in high-quality qubits},
  author = {Mehmandoost, M. and Dobrovitski, V. V.},
  journal = {Phys. Rev. Res.},
  volume = {6},
  issue = {3},
  pages = {033175},
  numpages = {18},
  year = {2024},
  publisher = {American Physical Society},
  doi = {10.1103/PhysRevResearch.6.033175},
  url = {https://link.aps.org/doi/10.1103/PhysRevResearch.6.033175}
}

@article{Elsayed2024,
  author  = {Elsayed, A. and Shehata, M. M. K. and Godfrin, C. and Kubicek, S. and Massar, S. and Canvel, Y. and Jussot, J. and Simion, G. and Mongillo, M. and Wan, D. and Govoreanu, B. and Radu, I. P. and Li, R. and Van Dorpe, P. and De Greve, K.},
  title   = {Low Charge Noise Quantum Dots with Industrial CMOS Manufacturing},
  journal = {npj Quantum Information},
  year    = {2024},
  volume  = {10},
  number  = {1},
  pages   = {70},
  doi     = {10.1038/s41534-024-00864-3},
  url     = {https://doi.org/10.1038/s41534-024-00864-3},
}

@article{Struck2020,
  author  = {Struck, Tom and Hollmann, Arne and Schauer, Floyd and Fedorets, Olexiy and Schmidbauer, Andreas and Sawano, Kentarou and Riemann, Helge and Abrosimov, Nikolay V. and Cywi\'nski, {\L}ukasz and Bougeard, Dominique and Schreiber, Lars R.},
  title   = {Low-frequency spin qubit energy splitting noise in highly purified {$^{28}$}Si/SiGe},
  journal = {npj Quantum Information},
  year    = {2020},
  volume  = {6},
  number  = {1},
  pages   = {40},
  doi     = {10.1038/s41534-024-00864-3},
  url     = {https://doi.org/10.1038/s41534-024-00864-3},
}

@article{Wolfe2024,
  title = {Control of threshold voltages in $\mathrm{Si}$/$\mathrm{Si}$${}_{0.7}$$\mathrm{Ge}$${}_{0.3}$ quantum devices via optical illumination},
  author = {Wolfe, M.A. and Coe, Brighton X. and Edwards, Justin S. and Kovach, Tyler J. and McJunkin, Thomas and Harpt, Benjamin and Savage, D.E. and Lagally, M.G. and McDermott, R. and Friesen, Mark and Kolkowitz, Shimon and Eriksson, M.A.},
  journal = {Phys. Rev. Appl.},
  volume = {22},
  issue = {3},
  pages = {034044},
  numpages = {8},
  year = {2024},
  publisher = {American Physical Society},
  doi = {10.1103/PhysRevApplied.22.034044},
  url = {https://link.aps.org/doi/10.1103/PhysRevApplied.22.034044}
}

@article{Kaczer2018,
title = {A brief overview of gate oxide defect properties and their relation to MOSFET instabilities and device and circuit time-dependent variability},
journal = {Microelectronics Reliability},
volume = {81},
pages = {186-194},
year = {2018},
issn = {0026-2714},
doi = {https://doi.org/10.1016/j.microrel.2017.11.022},
author = {B. Kaczer and J. Franco and P. Weckx and Ph.J. Roussel and V. Putcha and E. Bury and M. Simicic and A. Chasin and D. Linten and B. Parvais and F. Catthoor and G. Rzepa and M. Waltl and T. Grasser},
}

@article{Meyer2023,
    author = {Meyer, Marcel and D{\'e}prez, Corentin and van Abswoude, Timo R. and Meijer, Ilja N. and Liu, Dingshan and Wang, Chien-An and Karwal, Saurabh and Oosterhout, Stefan and Borsoi, Francesco and Sammak, Amir and Hendrickx, Nico W. and Scappucci, Giordano and Veldhorst, Menno},
    title = {Electrical Control of Uniformity in Quantum Dot Devices},
    journal = {Nano Lett.},
    volume = {23},
    number = {7},
    pages = {2522--2529},
    year = {2023},
    doi = {10.1021/acs.nanolett.2c04446},
    issn = {1530-6984},
    publisher = {American Chemical Society},
}

@article{Meyer2023b,
    author = {Meyer, Marcel and D{\'e}prez, Corentin and Meijer, Ilja N. and Unseld, Florian K. and Karwal, Saurabh and Sammak, Amir and Scappucci, Giordano and Vandersypen, Lieven M. K. and Veldhorst, Menno},
    title = {Single-Electron Occupation in Quantum Dot Arrays at Selectable Plunger Gate Voltage},
    journal = {Nano Lett.},
    volume = {23},
    number = {24},
    pages = {11593--11600},
    year = {2023},
    day = {27},
    doi = {10.1021/acs.nanolett.3c03349},
    issn = {1530-6984},
    publisher = {American Chemical Society},
}

@article{DegliEsposti2022,
    author = {Degli Esposti, Davide and Paquelet Wuetz, Brian and Fezzi, Viviana and Lodari, Mario and Sammak, Amir and Scappucci, Giordano},
    title = {Wafer-scale low-disorder 2DEG in 28Si/SiGe without an epitaxial Si cap},
    journal = {Applied Physics Letters},
    volume = {120},
    number = {18},
    pages = {184003},
    year = {2022},
    month = {05},
    doi = {10.1063/5.0088576},
    url = {https://doi.org/10.1063/5.0088576},
    eprint = {https://pubs.aip.org/aip/apl/article-pdf/doi/10.1063/5.0088576/16448053/184003_1_online.pdf},
}

@ARTICLE{Neyens2024,
   author = {Samuel Neyens and Otto K. Zietz and Thomas F. Watson and Florian Luthi and Aditi Nethwewala and Hubert C. George and Eric Henry and Mohammad Islam and Andrew J. Wagner and Felix Borjans and Elliot J. Connors and J. Corrigan and Matthew J. Curry, Daniel Keith and Roza Kotlyar and Lester F. Lampert and Mateusz T. Mądzik and Kent Millard and Fahd A. Mohiyaddin and Stefano Pellerano and Ravi Pillarisetty and Mick Ramsey and Rostyslav Savytskyy and Simon Schaal and James S. Clarke},
   title = { Probing single electrons across 300-mm spin qubit wafers.},
   journal = {Nature},
   volume = {629},
   pages = {80–95},
   year = {2024}
}

@ARTICLE{Hubert2025,
   author = {Hubert C. George and Mateusz T. Mądzik and Eric M. Henry and Andrew J. Wagner and Mohammad M. Islam and Felix Borjans and Elliot J. Connors and J. Corrigan and Matthew Curry and others},
   title = {12-Spin-Qubit Arrays Fabricated on a 300 mm Semiconductor Manufacturing Line.},
   journal = {Nano Lett.},
   volume = {25},
   pages = {1530-6984},
   year = {2025}
}

@article{Mistroni2024,
author = {Mistroni, Alberto and Reichmann, Felix and Yamamoto, Yuji and Z{\"o}llner, Marvin Hartwig and Capellini, Giovanni and Diebel, Laura and Bougeard, Dominique and Lisker, Marco},
title = {Low Disorder and High Mobility 2DEG in Si/SiGe Fabricated in 200 mm BiCMOS Pilot line},
journal = {ECS Transactions},
volume = {114},
pages = {123},
number = {2},
year = {2024},
doi = {10.1149/11402.0123ecst},
url = {https://doi.org/10.1149/11402.0123ecst},
}

@article{Mistroni2025,
    author = {Mistroni, Alberto and Lisker, Marco and Yamamoto, Yuji and Wen, Wei-Chen and Fidorra, Fabian and Tetzner, Henriette and Diebel, Laura K. and Visser, Lino and Anupam, Spandan and Mourik, Vincent and Schreiber, Lars R. and Bluhm, Hendrik and Bougeard, Dominique and Zoellner, Marvin H. and Capellini, Giovanni and Reichmann, Felix},
    title = {High yield, low disorder Si/SiGe heterostructures for spin qubit devices manufactured in a BiCMOS pilot line},
    journal = {Applied Physics Letters},
    volume = {127},
    number = {8},
    pages = {083503},
    year = {2025},
    doi = {10.1063/5.0285958},
}

@article{HRL2026,
    author = {{Members of the HRL Quantum Team and Collaborators}},
    title = {A digitally controlled silicon quantum processing unit},
    journal = {Nature},
    volume = {655},
    pages = {1154-1159},
    year = {2026},
    doi = {10.1038/s41586-026-10754-7},
}

@article{Su2019,
    author = {Su, Yi-Hsin and Chou, Kuan-Yu and Chuang, Yen and Lu, Tzu-Ming and Li, Jiun-Yun},
    title = {Electron mobility enhancement in an undoped Si/SiGe heterostructure by remote carrier screening},
    journal = {Journal of Applied Physics},
    volume = {125},
    number = {23},
    pages = {235705},
    year = {2019},
    month = {06},
    issn = {0021-8979},
    doi = {10.1063/1.5094848},
    url = {https://doi.org/10.1063/1.5094848},
    eprint = {https://pubs.aip.org/aip/jap/article-pdf/doi/10.1063/1.5094848/15231244/235705_1_online.pdf},
}

@article{Chiao2014,
    author = {Huang, Chiao-Ti and Li, Jiun-Yun and Chou, Kevin S. and Sturm, James C.},
    title = {Screening of remote charge scattering sites from the oxide/silicon interface of strained Si two-dimensional electron gases by an intermediate tunable shielding electron layer},
    journal = {Applied Physics Letters},
    volume = {104},
    number = {24},
    pages = {243510},
    year = {2014},
    month = {06},

    issn = {0003-6951},
    doi = {10.1063/1.4884650},
}

@article{Reichmann_2024,
doi = {10.1149/11402.0109ecst},
url = {https://doi.org/10.1149/11402.0109ecst},
year = {2024},
month = {sep},
publisher = {The Electrochemical Society, Inc.},
volume = {114},
number = {2},
pages = {109},
author = {Reichmann, Felix and Mistroni, Alberto and Yamamoto, Yuji and Kulse, Philipp and Marschmeyer, Steffen and Wolansky, Dirk and Fursenko, Oksana and Zöllner, Marvin Hartwig and Capellini, Giovanni and Diebel, Laura and Bougeard, Dominique and Lisker, Marco},
title = {(Invited) Advancing Si Spin Qubit Research: Process Integration of Hall Bar FETs on Si/SiGe in a 200mm BiCMOS Pilot Line},
journal = {ECS Transactions},
}

@article{Wilk2001,
    author = {Wilk, G. D. and Wallace, R. M. and Anthony, J. M.},
    title = {High-$\kappa$ gate dielectrics: Current status and materials properties considerations},
    journal = {Journal of Applied Physics},
    volume = {89},
    number = {10},
    pages = {5243-5275},
    year = {2001},
    month = {05},
    issn = {0021-8979},
    doi = {10.1063/1.1361065},
    url = {https://doi.org/10.1063/1.1361065},
    eprint = {https://pubs.aip.org/aip/jap/article-pdf/89/10/5243/19314247/5243_1_online.pdf},
}

@article{Monroe93,
  title = {Comparison of mobility-limiting mechanisms in high-mobility Si$_{1-x}$Ge$_x$ heterostructures},
  volume = {11},
  ISSN = {1520-8567},
  url = {http://dx.doi.org/10.1116/1.586471},
  DOI = {10.1116/1.586471},
  number = {4},
  journal = {Journal of Vacuum Science \&; Technology B: Microelectronics and Nanometer Structures Processing,  Measurement,  and Phenomena},
  publisher = {American Vacuum Society},
  author = {Monroe,  Don and Xie,  Y. H. and Fitzgerald,  E. A. and Silverman,  P. J. and Watson,  G. P.},
  year = {1993},
  month = {7},
  pages = {1731–1737}
}

@article{Elsayed2026,
    author = {Elsayed, Asser and Costa, Davide and Stehouwer, Lucas E. A. and Tosato, Alberto and Lodari, Mario and Paquelet Wuetz, Brian and Degli Esposti, Davide and Scappucci, Giordano},
    title = {Using Landau quantization to probe disorder in semiconductor heterostructures},
    journal = {Applied Physics Letters},
    volume = {128},
    number = {3},
    pages = {032101},
    year = {2026},
    month = {01},
    issn = {0003-6951},
    doi = {10.1063/5.0305352},
    url = {https://doi.org/10.1063/5.0305352},
    eprint = {https://pubs.aip.org/aip/apl/article-pdf/doi/10.1063/5.0305352/20875106/032101_1_5.0305352.pdf},
}

@article{Tracy2009,
  title = {Observation of percolation-induced two-dimensional metal-insulator transition in a Si MOSFET},
  author = {Tracy, L. A. and Hwang, E. H. and Eng, K. and Ten Eyck, G. A. and Nordberg, E. P. and Childs, K. and Carroll, M. S. and Lilly, M. P. and Das Sarma, S.},
  journal = {Phys. Rev. B},
  volume = {79},
  issue = {23},
  pages = {235307},
  numpages = {6},
  year = {2009},
  month = {6},
  publisher = {American Physical Society},
  doi = {10.1103/PhysRevB.79.235307},
  url = {https://link.aps.org/doi/10.1103/PhysRevB.79.235307}
}

@article{Kim2017,
    author = {Kim, J.-S. and Tyryshkin, A. M. and Lyon, S. A.},
    title = {Annealing shallow Si/SiO2 interface traps in electron-beam irradiated high-mobility metal-oxide-silicon transistors},
    journal = {Applied Physics Letters},
    volume = {110},
    number = {12},
    pages = {123505},
    year = {2017},
    month = {03},
    issn = {0003-6951},
    doi = {10.1063/1.4979035},
    url = {https://doi.org/10.1063/1.4979035},
    eprint = {https://pubs.aip.org/aip/apl/article-pdf/doi/10.1063/1.4979035/13151599/123505_1_online.pdf},
}

@article{Coleridge1991,
  title = {Small-angle scattering in two-dimensional electron gases},
  author = {Coleridge, P. T.},
  journal = {Phys. Rev. B},
  volume = {44},
  issue = {8},
  pages = {3793--3801},
  numpages = {0},
  year = {1991},
  month = {8},
  publisher = {American Physical Society},
  doi = {10.1103/PhysRevB.44.3793},
  url = {https://link.aps.org/doi/10.1103/PhysRevB.44.3793}
}

@article{DasSarma2013,
  title = {Two-dimensional metal-insulator transition as a potential fluctuation driven semiclassical transport phenomenon},
  author = {Das Sarma, S. and Hwang, E. H. and Li, Qiuzi},
  journal = {Phys. Rev. B},
  volume = {88},
  issue = {15},
  pages = {155310},
  numpages = {15},
  year = {2013},
  month = {10},
  publisher = {American Physical Society},
  doi = {10.1103/PhysRevB.88.155310},
  url = {https://link.aps.org/doi/10.1103/PhysRevB.88.155310}
}

@article{DasSarma2019,
  title = {Understanding disorder in silicon quantum computing platforms: Scattering mechanisms in Si/SiGe quantum wells},
  author = {Huang, Yi and Das Sarma, Sankar},
  journal = {Phys. Rev. B},
  volume = {109},
  issue = {12},
  pages = {125405},
  numpages = {19},
  year = {2024},
  month = {Mar},
  publisher = {American Physical Society},
  doi = {10.1103/PhysRevB.109.125405},
  url = {https://link.aps.org/doi/10.1103/PhysRevB.109.125405}
}

@article{Lu2011,
    author = {Lu, T. M. and Lee, C.-H. and Huang, S.-H. and Tsui, D. C. and Liu, C. W.},
    title = {Upper limit of two-dimensional electron density in enhancement-mode Si/SiGe heterostructure field-effect transistors},
    journal = {Applied Physics Letters},
    volume = {99},
    number = {15},
    pages = {153510},
    year = {2011},
    month = {10},
    issn = {0003-6951},
    doi = {10.1063/1.3652909},
    url = {https://doi.org/10.1063/1.3652909},
    eprint = {https://pubs.aip.org/aip/apl/article-pdf/doi/10.1063/1.3652909/14456974/153510_1_online.pdf},
}

@article{Zhang2016,
    author = {Zhang, Liangliang and Guo, Yuzheng and Hassan, Vinayak Vishwanath and Tang, Kechao and Foad, Majeed A. and Woicik, Joseph C. and Pianetta, Piero and Robertson, John and McIntyre, Paul C.},
    title = {Interface Engineering for
Atomic Layer Deposited Alumina Gate Dielectric on SiGe Substrates},
    journal = {ACS Applied Materials \& Interfaces},
    volume = {8},
    number = {29},
    pages = {19110-19118},
    year = {2016},
    month = {06},
    issn = {1944-8244},
    doi = {10.1021/acsami.6b03331},
    url = {https://doi.org/10.1021/acsami.6b03331},
    eprint = {https://pubs.acs.org/aamick/article-pdf/8/29/19110/7830840/am6b03331.pdf},
}

@article{Han2016,
    author = {Han, Jae-Hoon and Takenaka, Mitsuru and Takagi, Shinichi},
    title = {Analysis of interface trap density of plasma post-nitrided Al2O3/SiGe MOS interface with high Ge content using high-temperature conductance method},
    journal = {Journal of Applied Physics},
    volume = {120},
    number = {12},
    pages = {125707},
    year = {2016},
    month = {09},
    issn = {0021-8979},
    doi = {10.1063/1.4963877},
    url = {https://doi.org/10.1063/1.4963877},
    eprint = {https://pubs.aip.org/aip/jap/article-pdf/doi/10.1063/1.4963877/15188585/125707_1_online.pdf},
}

@article{Rahman2026,
  author  = {Rahman, Md. Mamunur and Vahapoglu, Ensar and Chan, Kok Wai and Tanttu, Tuomo and Dash, Ajit and Huang, Jonathan Yue and Yianni, Steve and Chenniappan, Venkatesh and Cifuentes, Jesús D. and Hudson, Fay E. and Escott, Christopher C. and Lee, Yik Kheng and Stuyck, Nard Dumoulin and Laucht, Arne and Morello, Andrea and Saraiva, Andre and Cole, Jared H. and Dzurak, Andrew S. and Lim, Wee Han},
  title   = {Gate-dielectric stack engineering for high-mobility and low-noise SiMOS quantum devices},
  journal = {npj Quantum Materials},
  year    = {2026},
  issn    = {2397-4648},
  doi     = {10.1038/s41535-026-00934-z},
  url     = {https://doi.org/10.1038/s41535-026-00934-z}
}

@article{Simoen2011,
doi = {10.1149/1.3628607},
url = {https://doi.org/10.1149/1.3628607},
year = {2011},
month = {10},
publisher = {The Electrochemical Society, Inc.},
volume = {41},
number = {4},
pages = {37},
author = {Simoen, Eddy and Rothschild, Aude and Vermang, Bart and Poortmans, Jef and Mertens, Robert},
title = {A Deep-Level Transient Spectroscopy Comparison of the SiO2/Si and Al2O3/Si Interface States},
journal = {ECS Transactions},
}

@article{Diebel2025,
    author = {Diebel, Laura K. and Zinkl, Lukas G. and Hötzinger, Andreas and Reichmann, Felix and Lisker, Marco and Yamamoto, Yuji and Bougeard, Dominique},
    title = {Impact of biased cooling on the operation of undoped silicon quantum well field-effect devices},
    journal = {AIP Advances},
    volume = {15},
    number = {3},
    pages = {035301},
    year = {2025},
    month = {03},
    issn = {2158-3226},
    doi = {10.1063/5.0250968},
    url = {https://doi.org/10.1063/5.0250968},
    eprint = {https://pubs.aip.org/aip/adv/article-pdf/doi/10.1063/5.0250968/20419524/035301_1_5.0250968.pdf},
}

@article{Fidorra2026,
author = {Fidorra, Fabian and Mistroni, Alberto and Hnida-Gut, Katarzyna E. and Reichmann, Felix and Adnadane, Meriem and Wen, Wei-Chen and Yamamoto, Yuji and Bärwolf, Florian and Schubert, Markus Andreas and Lisker, Marco},
title = {Ohmic Contact Engineering in Strained Si/SiGe Heterostructures for Cryo-Electronics Operating at 1.5 K},
journal = {physica status solidi (a)},
volume = {223},
number = {8},
pages = {e202501036},
doi = {https://doi.org/10.1002/pssa.202501036},
year = {2026}
}

@article{Chou2018,
    author = {Chou, Kuan-Yu and Hsu, Nai-Wen and Su, Yi-Hsin and Chou, Chung-Tao and Chiu, Po-Yuan and Chuang, Yen and Li, Jiun-Yun},
    title = {Temperature dependence of DC transport characteristics for a two-dimensional electron gas in an undoped Si/SiGe heterostructure},
    journal = {Applied Physics Letters},
    volume = {112},
    number = {8},
    pages = {083502},
    year = {2018},
    month = {02},
    issn = {0003-6951},
    doi = {10.1063/1.5018636},
    url = {https://doi.org/10.1063/1.5018636},
    eprint = {https://pubs.aip.org/aip/apl/article-pdf/doi/10.1063/1.5018636/14508980/083502_1_online.pdf},
}

@article{Laroche2015,
    author = {Laroche, D. and Huang, S.-H. and Nielsen, E. and Chuang, Y. and Li, J.-Y. and Liu, C. W. and Lu, T. M.},
    title = {Scattering mechanisms in shallow undoped Si/SiGe quantum wells},
    journal = {AIP Advances},
    volume = {5},
    number = {10},
    pages = {107106},
    year = {2015},
    month = {10},
    issn = {2158-3226},
    doi = {10.1063/1.4933026},
    url = {https://doi.org/10.1063/1.4933026},
    eprint = {https://pubs.aip.org/aip/adv/article-pdf/doi/10.1063/1.4933026/12984215/107106_1_online.pdf},
}

@misc{visser2026,
    author = {Visser, Lino and Mistroni, Alberto and Yamamoto, Yuji and Fidorra, Fabian and Fursenko, Oksana and Marschmeyer, Steffen and Zoellner, H. Marvin and Capellini, Giovanni and Bougeard, Dominique and Mourik, Vincent and Lisker, Marco and Reichmann, Felix},
    title = {Disorder Signatures Emerging at Millikelvin Temperatures in Si/SiGe Field-Effect Stacks},
    howpublished = {arXiv:2608.14224v1},
    year = {2026},
    doi = {10.48550/arXiv.2608.14224},
}

@article{BoHyun2003,
    author = {Kim, Bo Hyun and Ahn, Jin Hyung and Ahn, Byung Tae},
    title = {Finding interstitial oxygen in an Si substrate during low-temperature plasma oxidation},
    journal = {Applied Physics Letters},
    volume = {82},
    number = {16},
    pages = {2682-2684},
    year = {2003},
    month = {04},
	issn = {0003-6951},
    doi = {10.1063/1.1568168},
}

@article{Boogaard2009,
title = {Net negative charge in low-temperature SiO2 gate dielectric layers},
journal = {Microelectronic Engineering},
volume = {86},
number = {7},
pages = {1707-1710},
year = {2009},
note = {INFOS 2009},
issn = {0167-9317},
doi = {https://doi.org/10.1016/j.mee.2009.03.124},
author = {A. Boogaard and A.Y. Kovalgin and R.A.M. Wolters},
}

@article{HuckemannQDs2025,
author={Huckemann, Till and Muster, Pascal and Langheinrich, Wolfram and Brackmann, Varvara and Friedrich, Michael and Komeri{\v{c}}ki, Nikola D. and Diebel, Laura K. and Stie{\ss}, Verena and Bougeard, Dominique and Yamamoto, Yuji and Reichmann, Felix and Zoellner, Marvin H. and Dahl, Claus and Schreiber, Lars R. and Bluhm, Hendrik},
journal={IEEE Electron Device Letters}, 
title={Industrially Fabricated Single-Electron Quantum Dots in Si/Si--Ge Heterostructures}, 
year={2025},
volume={46},
number={5},
pages={868--871},
doi={10.1109/LED.2025.3553672},
url = {https://doi.org/10.1109/LED.2025.3553672},
}

@inproceedings{MusterShuttling2025,
author={Muster, P. and Langheinrich, W. and Huckemann, T. and Pregl, S. and Brackmann, V. and Friedrich, M. and Reichmann, F. and Komeri{\v{c}}ki, N. D. and Schreiber, L. R. and Bluhm, H.},
booktitle={2025 IEEE International Electron Devices Meeting (IEDM)}, 
title={High-fidelity single-electron shuttling in industrially fabricated spin qubit devices}, 
year={2025},
volume={},
number={},
pages={1--4},
doi={10.1109/IEDM50572.2025.11353490}
}

@article{LuMistroni2026ThermalBudget,
  author  = {Lu, Chen-Hsun and Mistroni, Alberto and Yamamoto, Yuji
             and Reichmann, Felix and Lisker, Marco and Richter, Carsten
             and Zoellner, Marvin Hartwig},
  title   = {Thermal Budget Tolerance in {Si/SiGe} Heterostructures:
             Implications for Quantum Device Fabrication},
  journal = {Advanced Electronic Materials},
  year    = {2026},
  volume={},
  number={},
  pages={1--11},
  eid     = {e70657},
  doi     = {10.1002/aelm.70657}
}

%\newpage

%\rule{0.05in}{1.75in}%
%\begin{minipage}[b][1.75in]{3.25in}
%  \sffamily
%  \frenchspacing

%  Some journals require a graphical entry for the Table of Contents. This
%  should be laid out ``print ready'' so that the sizing of the text is correct.

%  The space available depends on the journal: J. Am. Chem. Soc. allows 3.25 in
%  by 1.75 in and requires sanserif text. Some journals want different sizes:
%  you can easily adjust here.
  
%  The two rules either side of the content are there to help judge the height
%  of your material: they may be deleted once not required.
  
%\end{minipage}%
%\rule{0.05in}{1.75in}

\end{document}